\documentclass[12pt]{article}
\usepackage{amssymb,tabularx,multirow,amsmath,natbib, epsfig, threeparttable, amstext, subfigure,xcolor,bbm,wrapfig,graphicx,color, booktabs, array, pdflscape}
\usepackage{tikz} \usetikzlibrary{arrows.meta}
\usepackage[ruled,vlined]{algorithm2e}  
\usepackage[hidelinks]{hyperref}

\usepackage[margin=1.0in]{geometry}

\title{The Price of Velocity: A Causal Analysis of Pitcher Injury Risk}
\author{Amanda Glazer, Scott Powers, Rose Graves, Marina Vannucci}

\begin{document}

\maketitle

\begin{abstract}
Ulnar collateral ligament (UCL) injuries have become an increasing concern in professional baseball, with fastball velocity widely cited as a risk factor. However, existing studies are largely correlational, comparing injured and non-injured pitchers on average velocity rather than estimating the causal effect of a velocity \textit{change} on subsequent injury risk. We develop a three-step causal framework to address this gap. First, we apply a changepoint detection algorithm to identify pitchers who exhibit a statistically significant sustained increase in four-seam fastball velocity. Second, we construct a matched cohort using an efficient implementation of GroupMatch with instance replacement, which accommodates rolling treatment assignment by matching treated pitcher-starts to comparable control pitcher-starts flexibly across time. Third, we estimate the survival probability causal effect (SPCE) using weighted Kaplan-Meier estimators, with inference via block bootstrap. Applying this framework to pitch-level Statcast data from the 2017--2024 MLB seasons, we find no statistically significant evidence that a sustained fastball velocity increase elevates UCL surgery risk over our follow-up period. However, the estimated effects are too uncertain to rule out clinically meaningful increases in injury risk. Beyond baseball, our framework applies whenever treatment status and onset must be inferred from longitudinal data, and we make explicit the identification assumptions it requires.
\end{abstract}

\section{Introduction}

Ulnar collateral ligament (UCL) injuries have become an increasingly large concern in professional baseball, with rates of UCL, or ``Tommy John,'' surgery rising over the past two decades \citep{blum2024velocity}.
UCL surgery typically requires 12-18 months of recovery before a Major League Baseball (MLB) player is able to pitch again at the major league level, if at all.
Due to the substantial negative impact on player health and performance, there is serious interest in identifying modifiable risk factors that could inform UCL injury prevention.

A large body of literature has focused on identifying risk factors for elbow injury among MLB pitchers, with much of this work centering on fastball velocity. 
The four-seam fastball is both the most commonly thrown pitch in MLB and, on average, the fastest, so a pitcher's four-seam velocity is a natural proxy for how hard they throw overall; harder throwing plausibly places increased strain on the UCL and elevates injury risk.
Consistent with this reasoning, numerous studies have found a positive association between fastball velocity and elbow injury risk \citep{chalmers_fastball_2016, whiteside_predictors_2016, defroda_risk_2016, prodromo_pitch_2016, mastroianni_advanced_2025}, and MLB's own internal qualitative study from 2024 identified rising fastball velocities as a likely cause of the league-wide increase in pitcher injuries \citep{blum2024velocity}.

This evidence, however, is correlational and cannot establish whether increases in fastball velocity themselves causally increase injury risk. In fact, several studies using MLB data have failed to find a statistically significant difference in pitch velocity between pitchers who underwent UCL reconstruction and matched-control pitchers who did not \citep{keller2016major, portney2019influence, cohen2022using}. 
These conflicting findings may result in part from differences in confounding control across studies: cohorts that are not matched on factors such as age, MLB experience, performance quality, workload, or underlying pitching mechanics may show a velocity–injury association that is driven by these correlated factors rather than by velocity itself \citep{portney2019influence}.

Pitchers who throw harder may systematically differ from those who throw softer in ways that independently affect injury risk, such as mechanical profile, workload, and injury history. These differences are compounded by the fact that MLB pitchers are a highly selected population, since reaching and remaining in the major leagues depends strongly on velocity, performance, and health. This selection means that velocity is closely intertwined with other factors that affect injury risk, consistent with the conflicting findings above, and that pitchers who experience a velocity increase may have few close comparators among those who do not. We therefore expect any design that requires close comparisons to retain only a subset of pitchers with velocity increases, and our conclusions apply to pitchers who have already reached the major leagues and for whom comparable controls exist. Because velocity changes cannot be randomly assigned, estimating their causal effect requires a careful analysis of observational data.

Quantifying the causal effect of a pitcher's velocity increase on injury risk poses several methodological challenges. First, defining treatment itself is not straightforward: velocity fluctuates naturally from pitch to pitch and generally declines gradually over a pitcher's career due to aging, so a single fast start or an arbitrary threshold comparison is not sufficient to identify an actual sustained shift in a pitcher's underlying velocity. Isolating true increases from natural noise requires a principled statistical procedure rather than an ad hoc rule. Second, finding matched controls is complicated by the fact that pitchers can experience a velocity increase at any point across multiple seasons, meaning treatment assignment occurs on a rolling basis (i.e., rolling enrollment) rather than at a single shared calendar time, as is typically assumed in standard matching frameworks. Third, even with an appropriate matched comparison, choosing the right estimand is critical: the hazard ratio, though commonly used in survival analysis, does not have a causal interpretation outside of restrictive conditions, because it implicitly conditions on survival to time $t$, a variable that is itself affected by treatment \citep{hernan2010hazards, martinussen2020subtleties}. An estimand robust to this issue is needed to draw valid causal conclusions about injury risk.

More broadly, this setting illustrates a class of causal inference problems in which neither treatment status nor treatment onset is directly observed, but both must be inferred from a noisy longitudinal process. Unlike conventional rolling enrollment designs, the construction of the treated and control cohorts therefore depends on a preliminary detection procedure that may itself be influenced by subsequent outcomes. This introduces additional challenges for causal identification beyond those associated with asynchronous treatment assignment and time-to-event outcomes. We develop an integrated framework for addressing these challenges and make explicit the assumptions required for causal interpretation.

Our work also contributes to a small but growing literature applying formal causal inference methods to sports analytics. \citet{gibbs2022causal} study the effect of calling a timeout on
stopping an opposing run in basketball, offering a particularly careful treatment of the assumptions underlying causal identification in this setting, including the stable unit-treatment-value assumption (SUTVA). Other applications in basketball include the causal effect of the two-for-one strategy \citep{sasan2026causal} and of in-game momentum \citep{weimer2023causal}, as well as causal approaches to translating player performance across leagues \citep{glazer2026nuthin}; in football, the causal effect of fourth-down decision-making \citep{yam2019lost}; and in baseball, the causal effect of plate discipline \citep{vock2018estimating}, pitching strategy \citep{nakahara2023pitching}, and double steals \citep{ortega2026double}.
To our knowledge, no prior work has applied a formal causal inference framework to the important problem of estimating the effect of a velocity changepoint on subsequent UCL surgery risk. 

To address these methodological challenges and to fill this gap in the literature, we develop a causal framework that evaluates the effect of a sustained velocity increase on subsequent elbow injury risk. We proceed in three steps that correspond to the methodological challenges above:

\begin{enumerate}
    \item \textbf{Identify treated units:} to address the challenge of defining treatment, we apply a changepoint detection algorithm to flag starting pitchers who exhibit a statistically significant \textit{increase} in their fastball velocity by at least $1$ mile per hour (mph).
    
    \item \textbf{Construct matched control units:} to accommodate rolling treatment assignment, we use the GroupMatch with instance replacement matching method \citep{pimentel2020optimal, glazer2023robust}, which allows treated pitchers to be matched
    to similar control pitcher-timepoints flexibly across time rather than at a single calendar date, considering all eligible starts as potential controls. The existing implementation of this algorithm \citep{gellerGM} is computationally infeasible at the scale of our dataset, so we implement an efficient variant that preserves its design features and further extend it to allow covariate calipers, ensuring close matches on key covariates within matched sets.
    
    \item \textbf{Estimate causal effects on injury risk:} to avoid the non-causal interpretation of the hazard ratio, we compare treated and control units using the survival probability causal effect \citep{mao2018propensity}:
    $$
    \hat{\Delta}_{\text{SPCE}}(t^*) = \hat{S_1}(t^*) - \hat{S_0}(t^*)
    $$
    where $\hat{S}_Z(t^*)$ is the Kaplan-Meier estimate of the survival function for group $Z$ at time $t^*$.
\end{enumerate}

Applying this framework, we find no clear evidence that a sustained fastball velocity increase elevates the risk of UCL surgery or throwing arm/elbow Injured List (IL) placement over the follow-up available within our 2017--2024 study window. However, the uncertainty in the estimated effects and the limitations of the observational design warrant caution in interpreting these findings.

The paper is organized as follows.
Section~\ref{sec:data} describes the data sources and construction of pitcher-level covariates. 
Section~\ref{sec:treatment} defines the treatment, a statistically 
significant sustained increase in fastball velocity, and describes the changepoint detection algorithm used to identify treated units. 
Section~\ref{sec:matching} introduces the matching framework, including the adaptation of the GroupMatch algorithm for this setting. 
Section~\ref{sec:spce} defines the survival probability causal effect and describes the estimation procedure, as well as assumptions. Section~\ref{sec:results} presents the results, including covariate balance diagnostics and treatment effect estimates. Section~\ref{sec:discuss} discusses limitations and directions for future work.

\section{Data}
\label{sec:data}
We use pitch-level data from the 2017–2024 Major League Baseball seasons obtained from Baseball Savant. 

For each pitch, we extract pitch type, velocity, spin rate, and vertical break. Fastballs include generic fastballs (FA), four-seam fastballs (FF), cutters (FC), and sinkers (SI). Using these data, we construct start-level features by computing rolling averages over each pitcher’s three most recent starts. The metrics included are summarized in Table~\ref{tab:start-metrics}.

\begin{table}[h!]
\centering
\begin{tabular}{lp{8cm}}
\hline
\textbf{Metric} & \textbf{Definition} \\
\hline
Fastball spin rate & Mean spin of FA, FF, FC, SI pitches \\
Four-seam vertical break & Mean vertical break (with gravity) of FF pitches \\
Slider/sweeper spin rate & Mean spin of SL and ST pitches \\
Curveball spin rate & Mean spin of CU and KC pitches \\
Total pitches thrown & Total pitches in the start \\
Percent fastballs thrown & Percent of total pitches that are FA, FF, FC, or SI \\
Percent sliders/sweepers thrown & Percent of total pitches that are SL or ST \\
Percent curveballs thrown & Percent of total pitches that are CU or KC \\
Percent changeups and splitters thrown & Percent of total pitches that are CH or FS \\
\hline
\end{tabular}
\caption{Start-level rolling metrics (3-start window)}
\label{tab:start-metrics}
\end{table}

In addition to the pitch characteristics calculated over the 3-start rolling window, we also calculate pitcher age (on game date), the pitcher’s appearance number within the season, and the total number of pitches thrown in the previous calendar year. 

We also consider injury data from Injured List (IL) placements from 2012-2025 and publicly reported UCL tears resulting in UCL reconstruction (``Tommy John surgery''), UCL repair with internal brace surgery, or hybrid UCL surgeries from 2010-2025 \citep{roegele_tj_list}.
These data allow us to construct pre-treatment and time-varying injury history covariates that capture a pitcher's baseline elbow health and recent injury burden. Table~\ref{tab:injury-metrics} summarizes the injury-related features included in our analysis.

\begin{table}[h!]
\centering
\begin{tabular}{lp{8cm}}
\hline
\textbf{Metric} & \textbf{Definition} \\
\hline
Prior UCL surgery & Indicator for any UCL reconstruction/repair prior to the velocity changepoint \\
UCL surgery (last 3 years) & Indicator for any UCL reconstruction/repair in the three years prior to the velocity changepoint \\
Any arm/elbow IL stint (previous season) & Binary indicator for at least one throwing arm/elbow IL placement in previous season \\
\hline
\end{tabular}
\caption{Injury covariates included in the analysis.}
\label{tab:injury-metrics}
\end{table}

\section{Treatment definition}
\label{sec:treatment}

To determine the causal effect of an increase in velocity on pitcher elbow injury risk, we must identify pitchers that experienced an increase in velocity, i.e., our ``treated'' units.

Let pitchers be indexed by $i = 1, ..., N$. We observe a time series of four-seam fastball velocities $\{ v_{it} : t = 1, ..., N_i \}$, where $t$ indexes the pitch number, and $N_i$ is the total number of four-seam fastballs that pitcher $i$ threw. 

We model the observed velocities as
$$
v_{it} = \mu_{it} + \epsilon_{it}
$$

where $\epsilon_{it}$ is a noise term with zero mean and finite variance. We assume that $\mu_{i1}, ..., \mu_{iN_i}$ is piecewise constant with $k_i \geq 0$ changepoints:
$\mu_{i, \tau_{i, j} + 1} = \mu_{i, \tau_{i,j} + 2} = ...  = \mu_{i, \tau_{i,j+1}} \neq \mu_{i, \tau_{i,j+1}+1}$ for $j = 0, ..., k_i-1$.
We represent $\tau_{ij}$ as the changepoints for player $i$, $0 < \tau_{i, 1} < ... < \tau_{i, k_i} < \tau_{i, k_i+1} < N_i$. 
If $k_i = 0$, pitcher $i$ has no changepoints and $\mu_{i1} = ... = \mu_{iN_i}$ is constant across their career.

The $j$th changepoint $\tau_{ij}$ for player $i$ corresponds to a jump in the mean equal to 

$$
\Delta_{ij} = \mu_{i, \tau_{ij}+1} - \mu_{i, \tau_{ij}}.
$$

We are interested in changepoints that correspond to an \textit{increase} in velocity, i.e., $\Delta_{ij} \geq 0$. 
Based on the aging curve analysis in Appendix A, we considered a minimal detectable jump size $\delta = 1$, such that $\Delta_{ij} \geq \delta$.
Appendix~C repeats the full analysis with $\delta = 0.5$, the smallest increase that departs from a pitcher's expected aging trajectory, and finds substantively similar results.

For a pitcher $i$, we estimated their velocity changepoints $\{ \hat\tau_{ij} \}$, restricted to confirmed increases satisfying $\Delta_{ij} \geq \delta$, using the method outlined in \citet{glazer2025tractable}. This algorithm identifies candidate changepoints by maximizing a likelihood ratio statistic across all odd-indexed timepoints. Then, candidate changepoints are evaluated on the even-indexed timepoints (i.e., using split sample inference) using a permutation test with shift parameter $\delta$, which tests whether the jump size at each candidate changepoint is at least $\delta$. If the $p$-value from the permutation test is less than $\alpha = 0.05$ then we declare the candidate changepoint a confirmed changepoint.
\citet{glazer2025tractable} show that this procedure controls
Type~I error at the nominal level and reports its power as a function of jump size and series length.
In simulations with a single known changepoint, the procedure locates the changepoint to within a few pitches among detected series, with detection probability depending on series length and jump size (see Appendix~B).

The changepoint detection algorithm was run on any pitcher who threw at least 80 four-seam fastballs and at least one season pitching as a starter (which we define as an average of at least 75 pitches/game for that season). 
For pitchers with multiple detected changepoints, the first changepoint was considered the time of entry into ``treatment.'' We let $\hat\tau_{i,1}$ denote the pitch number of pitcher $i$'s treatment time (i.e., their first confirmed changepoint), and let $s_i(\hat\tau_{i,1})$ denote the pitcher-start containing pitch $\hat\tau_{i,1}$. We define the set of treated pitcher-starts as
$$
\mathcal{T} = \{ s_i(\hat\tau_{i,1}) : i \text{ has a confirmed changepoint} \}.
$$

\begin{figure}[!ht]
    \centering
    \includegraphics[width=0.8\linewidth]{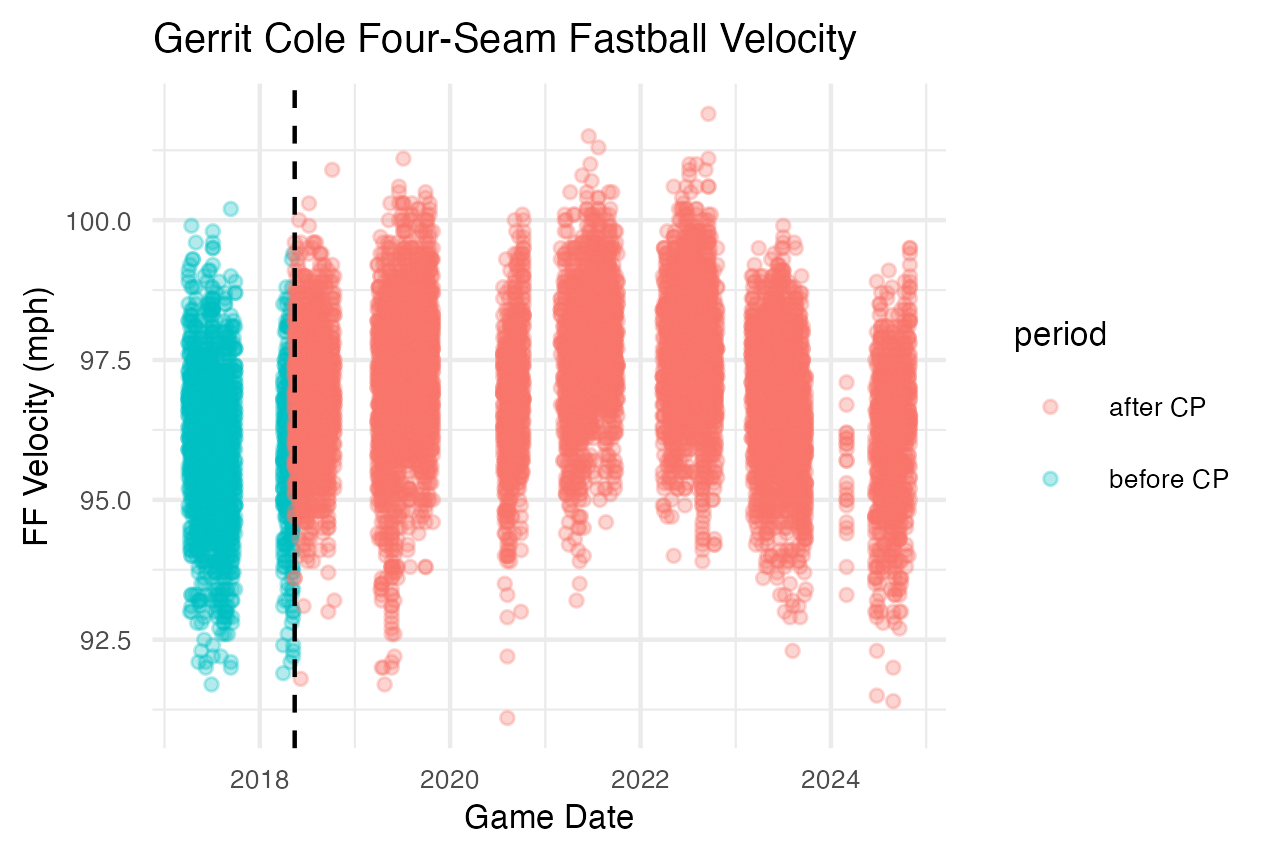}
    \caption{Gerrit Cole’s four-seam fastball velocity with detected changepoint in May 2018. Points represent pitch-level velocities, colored by period relative to each changepoint.}
    \label{fig:cole-cp}
\end{figure}

To illustrate the changepoint procedure in practice, Figure~\ref{fig:cole-cp} shows a detected changepoint in Gerrit Cole’s four-seam fastball velocity. The changepoint in May 2018 coincides with Cole joining the Houston Astros and significantly reducing his slider usage in favor of a four-seam-heavy approach \citep{sawchik2019cole}, after which his fastball velocity remains elevated for several seasons before gradually declining with age.

\section{Matching method: GroupMatch with instance replacement}
\label{sec:matching}
To match our identified ``treated'' pitchers (i.e., those with a velocity increase) to similar ``control'' pitchers (i.e., those without a velocity increase), we consider control timepoints immediately following each pitcher-start in the \textit{regular season}. 
While post-season pitches are included in the calculation of covariates (e.g., number of pitches thrown in the last year), post-season starts are not used as matching timepoints due to differences between postseason and regular-season pitching (e.g., pitchers often throw with greater effort and less volume in the postseason).
We do not include pitchers in our control set that experienced an increase in velocity of at least $\delta$ at any point in their career. 

We match on the covariates listed in Table~\ref{tab:start-metrics}, as well as pitcher age (on game date), game date (month and day), game year, the pitcher's appearance number within the season, and the total number of MLB pitches thrown and average MLB fastball velocity in the last 365 days. We also include the injury covariates listed in Table~\ref{tab:injury-metrics}.
Start dates in 2017 were excluded from the match as 2017 is the first season in our dataset, so the calculation of some covariates, e.g., number of MLB pitches thrown in the last 365 days, will not be accurate for 2017 game dates.

\begin{figure}
    \centering
    \includegraphics[width=0.9\linewidth]{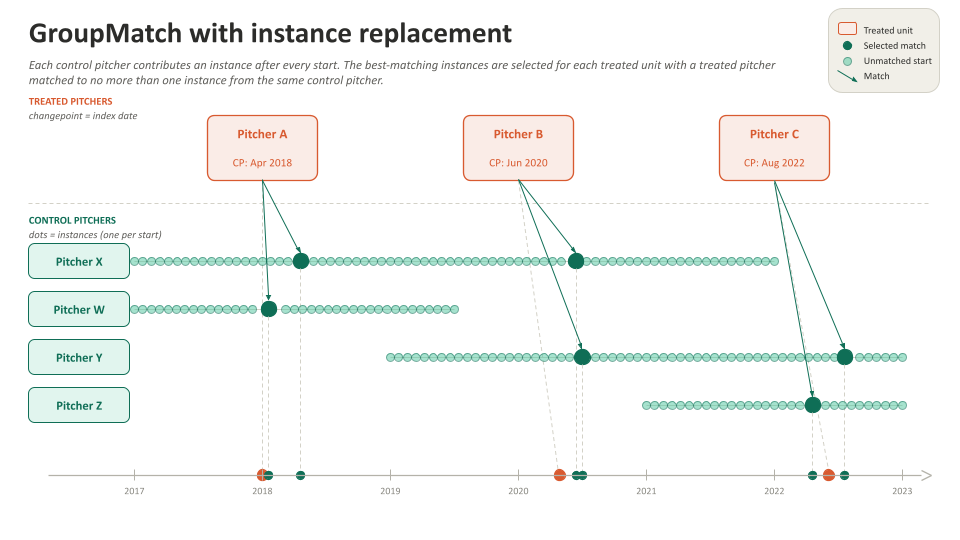}
    \caption{Example of GroupMatch with instance replacement. Treated pitchers match to two control instances (i.e., starts). Control instances can be matched to more than one treated pitcher, but treated pitchers cannot match to more than one instance from the same control pitcher.}
    \label{fig:gm_diagram}
\end{figure}

We use the matching method, GroupMatch with instance replacement, described in \citet{glazer2023robust} and match on Mahalanobis distance computed across all matching covariates. GroupMatch with instance replacement allows treated pitchers (i.e., those with a velocity increase) to match with multiple control instances (i.e., starts), but does not allow a treated pitcher to match to more than one instance from the same control pitcher. Figure~\ref{fig:gm_diagram} visualizes this matching method with a small toy example.

\citet{glazer2023robust} implement GroupMatch with
instance replacement as a network flow problem, but note that under instance replacement the match for each treated unit does not depend on the matches of other treated units. The best matches are therefore the nearest control instances drawn from distinct control pitchers. The network implementation \citep{pimentel2020optimal, gellerGM} does not scale to our data, so we implement this unit-wise procedure directly (Algorithm~\ref{alg:groupmatch-calipers}). 

\begin{algorithm}[!ht]
\SetAlgoLined
\KwIn{Treated pitcher-starts $\mathcal{T}$; control pitcher-starts $\mathcal{C}$; covariate calipers $\gamma$; exact-match covariates $\mathcal{E}$; maximum controls per treated unit $k_{\max}$}
\KwOut{Matched sets $\{M_u\}_{u \in \mathcal{T}}$ with control weights}
\For{each treated pitcher-start $u \in \mathcal{T}$}{
    Compute the Mahalanobis distance $d(u, c)$ to all $c \in \mathcal{C}$\;
    Exclude any $c$ that exceeds the caliper $\gamma$ on any covariate, or fails to exactly match $u$ on $\mathcal{E}$\;
    Order the remaining candidates by $d(u, c)$\;
    Select the $k \le k_{\max}$ closest candidates, allowing at most one start per control pitcher\;
    \eIf{$k \geq 1$}{
        Form matched set $M_u = \{c_1, \dots, c_k\}$, assigning weight $1/k$ to each $c_i \in M_u$\;
    }{
        Discard $u$ (no eligible control found)\;
    }
}
\caption{GroupMatch with instance replacement and covariate calipers}
\label{alg:groupmatch-calipers}
\end{algorithm}

We further extend this implementation with covariate calipers and exact-match constraints, which only restrict each treated unit's set of eligible controls, and with a variable number of controls per treated unit ($k \le k_{\max}$, weighted $1/k$).
Calipers restrict matches to control pitcher-starts within a pre-specified distance on covariates: fastball velocity (0.25 SD), age (1 SD), and pitch characteristics including spin rates, pitch usage percentages, and workload measures (1 SD each). We additionally enforce exact matching on prior UCL surgery history, prior-season arm/elbow IL stint, and an indicator for whether the start occurred during the pandemic-shortened 2020 season. Matching uses a variable ratio of $1{:}k$ controls per treated unit ($k = 1, \dots, 10$), retaining all treated units with at least one eligible control. Within each matched set, control observations are weighted by $1/k$ so that every matched set contributes equally to the estimate regardless of how many controls it contains.

\section{Survival probability causal effect}
\label{sec:spce}
Following the matched cohort construction described above, we estimate the causal effect of a sustained fastball velocity increase on subsequent elbow injury risk using the survival probability causal effect (SPCE) framework \citep{mao2018propensity}. For each matched unit, we define time zero as the index date: the changepoint game date for treated pitchers, and the corresponding matched game date for control pitchers.

\subsection{Outcome and follow-up}

We consider two outcomes of interest: 1) UCL surgery and 2) throwing arm IL placement. UCL surgery is defined as any UCL reconstruction (i.e., Tommy John surgery), UCL repair with internal brace, or hybrid UCL procedure  occurring after the index date. Surgery dates were obtained from publicly reported records spanning 2010--2025 \citep{roegele_tj_list}. 
Throwing arm IL placement is defined as any Injured List stint due to a throwing arm or elbow injury occurring after the index date.

For both outcomes, pitchers are followed from their index date until the event of interest, retirement from professional baseball (defined as last observed MLB appearance), or the end of the study period (October 1, 2024), whichever occurs first. Censoring at last observed MLB appearance accounts for pitchers who left the league without experiencing the outcome, avoiding the assumption that all pitchers remained at risk through 2024.

\subsection{Estimand}

Let $T_i$ denote the time (in pitches) from the index date to the outcome (UCL surgery or throwing arm IL placement) for unit $i$, and let $Z_i \in \{0,1\}$ indicate control and treated status, respectively. Let
$T_i(1)$ and $T_i(0)$ denote the potential times to outcome with and without a sustained velocity increase, and let $\mathcal{T}_{\mathrm{m}} \subseteq
\mathcal{T}$ denote the treated pitcher-starts retained after matching (those with at least one eligible control in Algorithm~\ref{alg:groupmatch-calipers}). For $z \in \{0,1\}$, define
\[
  S_z(t) = P\big(T_i(z) > t \mid i \in \mathcal{T}_{\mathrm{m}}\big).
\]
We focus on the survival probability causal effect at time $t^*$,
\[
  \Delta_{\mathrm{SPCE}}(t^*) = S_1(t^*) - S_0(t^*),
\]
an effect on the treated, restricted to treated pitcher-starts for which comparable controls exist. A negative value indicates that the velocity increase lowers survival probability, i.e., raises the incidence of the
outcome by time $t^*$.

\subsection{Estimation}
We estimate the survival functions $S_0(t)$ and $S_1(t)$ separately for control and treated pitchers using the Kaplan-Meier estimator \citep{kaplan1958nonparametric}. The Kaplan-Meier estimator is given by:

\begin{equation}
\hat{S}_z(t) = \prod_{m: t_m \leq t} \left(1-\frac{d_{z, m}}{n_{z, m}}\right)
\label{eq:km}
\end{equation}

where $t_m$ is a time where at least one UCL surgery/throwing arm IL placement is observed in group $z$, $d_{z, m}$ is the number of surgeries/IL placements at $t_m$, and $n_{z, m}$ is the number of pitchers at risk just prior to $t_m$ (i.e., pitchers who have neither undergone surgery/IL placement nor been censored).

The SPCE is then estimated as the difference between the control and treatment group survival curves at each time point of interest:

\begin{equation}
    \hat{\Delta}_{\text{SPCE}}(t^*) = \hat{S}_1(t^*) - \hat{S}_0(t^*)
    \label{eq:spce}
\end{equation}

A negative value of $\hat{\Delta}_{\text{SPCE}}(t^*)$ indicates that treated pitchers have lower survival probability, equivalently, higher cumulative UCL surgery/throwing arm IL placement incidence, at time $t^*$ relative to matched controls. We evaluate $\hat{\Delta}_{\text{SPCE}}(t^*)$ at $t^* \in \{1000, 2000, 3000, 4000, 5000\}$ pitches post-index for the UCL surgery outcome and at $t^* \in \{500, 1000, 1500, 2000\}$ pitches post-index for the throwing arm IL placement outcome.
To account for the variable-ratio matched design, control observations are weighted by $1/k_j$, where $k_j$ is the number of controls in matched set $j$, ensuring each matched set contributes equally to the estimated survival curves regardless of the number of matched controls.

To obtain standard errors and confidence intervals for $\hat{\Delta}_{\text{SPCE}}(t^*)$, we use a block bootstrap, resampling pitchers (both treated and control) with replacement. If a control pitcher appears in multiple matched sets, all of his appearances (and associated weights) are resampled together as a single unit, following \citet{glazer2023robust}. For each bootstrap replicate, we recompute the weighted Kaplan-Meier estimates $\hat{S}_1(t^*)$ and $\hat{S}_0(t^*)$ and the resulting $\hat{\Delta}_{\text{SPCE}}(t^*)$; standard errors are taken as the empirical standard deviation of $\hat{\Delta}_{\text{SPCE}}(t^*)$ across $B = 1000$ replicates.

To assess residual confounding by general injury risk, we conducted a negative control analysis using first lower-body (knee/ankle) IL placement as the outcome, with the same matched sample, estimator, and bootstrap procedure (see Appendix D).

\subsection{Assumptions}

\begin{figure}[t]
\centering
\begin{tikzpicture}[
  >={Stealth[length=2.5mm]},
  font=\small,
  base/.style={rounded corners=3pt, draw, thick, minimum height=8mm,
               minimum width=24mm, align=center},
  obs/.style={base},
  lat/.style={base, dashed},
  cond/.style={base, rounded corners=0pt, double, double distance=1pt},
  edge/.style={->, thick},
  uedge/.style={->, thick, dashed, gray}
]
  \node[obs]  (X)  at (0,0)      {Covariates};
  \node[lat]  (Zs) at (3.3,0)    {Increase at\\index start};
  \node[obs]  (T)  at (6.6,0)    {Injury};
  \node[lat]  (Zp) at (9.9,0)    {Later\\increase};
  \node[obs]  (V)  at (5,2.5)    {Later\\velocity};
  \node[cond] (Zh) at (8.6,2.5)  {Detected\\status};
  \node[lat]  (U)  at (1.6,-2.3) {Unmeasured\\confounders};

  \draw[edge] (X) -- (Zs);
  \draw[edge] (Zs) -- (T);
  \draw[edge] (X) to[bend right=25] (T);
  \draw[edge] (X) to[bend right=32] (Zp);
  \draw[edge] (X) to[bend left=30] (V);
  \draw[edge] (Zs) -- (V);
  \draw[edge] (Zp) -- (V);
  \draw[edge] (V) -- (Zh);
  \draw[edge, red] (T) -- (V);
  \draw[edge, blue] (T) -- (Zp);
  \draw[uedge] (U) -- (Zs);
  \draw[uedge] (U) -- (T);
\end{tikzpicture}
\caption{Causal diagram for a pitcher-start. Dashed boxes are unobserved, and the double-bordered box is the variable the analysis conditions on.
``Increase at index start'' and ``Later increase'' denote true sustained
velocity increases at and after the index start; a control pitcher-start
($Z_i^* = 0$) requires neither, and for such starts the
injury outcome is $T_i(0)$. The unconfoundedness assumption rules out
the dashed arrows from unmeasured confounders and the blue arrow, by which
an injury, whether or not it ends a career, alters the opportunity to
later experience a velocity increase. The outcome-independent detection
assumption rules out the red arrow, by which an injury affects whether an
increase is detected.}
\label{fig:dag}
\end{figure}
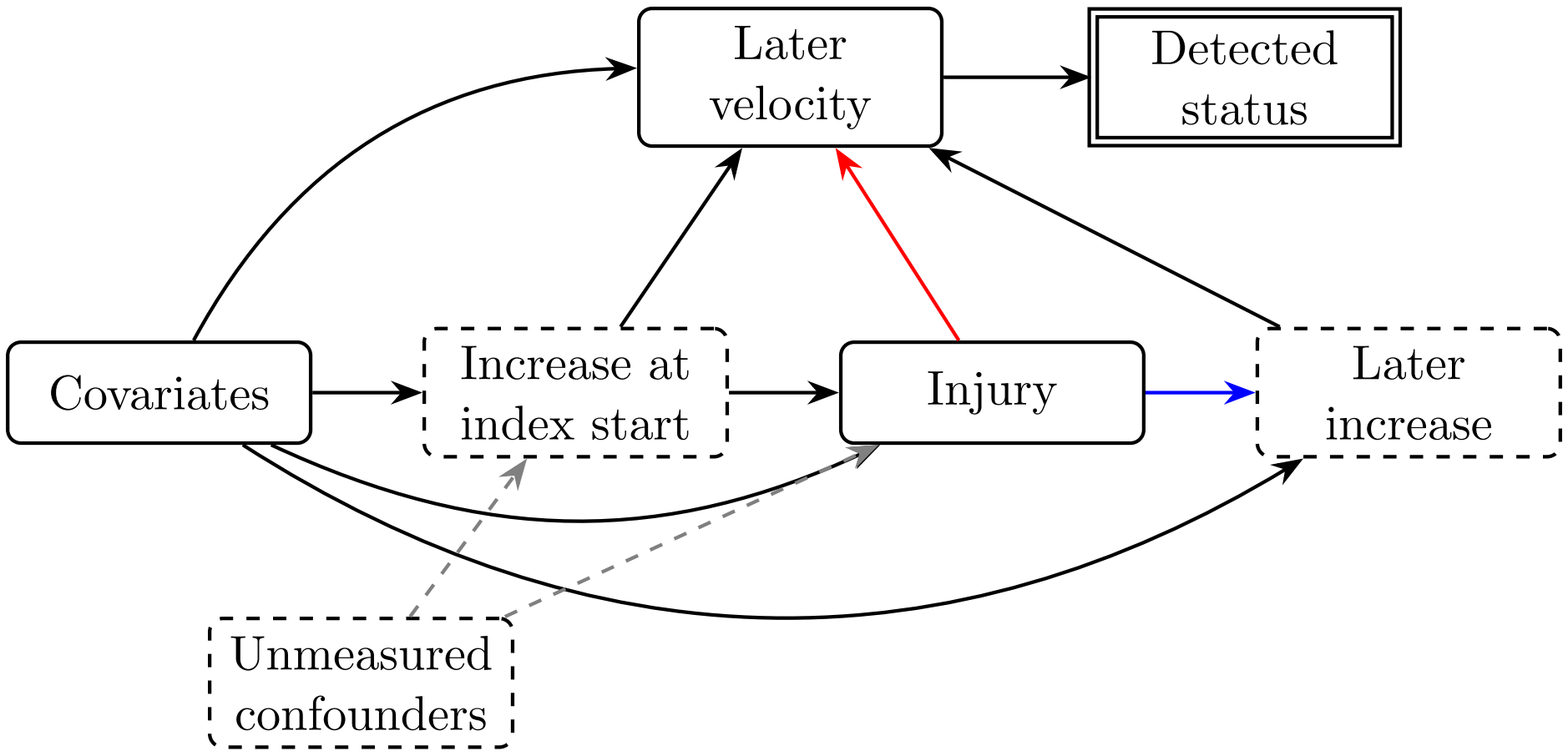

$S_1(t^*)$ can be estimated directly from the treated pitchers retained
after matching. Estimating $S_0(t^*)$ from the matched control pitchers
requires the following assumptions, which are summarized in the causal
diagram in Figure~\ref{fig:dag}. 
Because our treatment indicator is based
on detected changepoints, we distinguish detected from true treatment
status: $\hat{Z}_i$ denotes detected status (so $Z_i = \hat{Z}_i$ in the
analysis), and $Z_i^* = 1$ if pitcher-start $i$ is the start of the
pitcher's first true sustained velocity increase, while $Z_i^* = 0$ if the pitcher never experiences one. 
The first six assumptions follow the identification assumptions for GroupMatch \citep{glazer2023robust} and standard survival analysis; the last two are specific to our setting, in which treatment is detected from the data rather than directly observed.

\paragraph{Consistency.} The observed outcome equals the potential outcome under the treatment actually received: $T_i = T_i(Z^*_i)$.

\paragraph{Unconfoundedness.} 
Let $r_i$ denote the calendar time of unit $i$'s index start. Conditional on the matching covariates and calendar time, true treatment status is independent of the potential outcome under control:
\[
  T_i(0) \perp Z_i^* \mid X_i, r_i.
\]
Because our estimand is an effect on the treated, we require this only for $T_i(0)$. 
Since $Z_i^* = 0$ requires that the pitcher never experience a velocity increase, this assumption also rules out injury affecting whether a
pitcher later experiences one (blue arrow in Figure~\ref{fig:dag}).
This is the analog of the L-ignorability assumption in \citet{glazer2023robust}, which requires that eventual treatment status
be unrelated to potential outcomes given covariates. This assumption
requires that after matching on mechanical profile, workload, age,
calendar year, and injury history, the remaining difference in elbow
injury rates between treated and control pitchers is attributable to the
fastball velocity changepoint and not to other pre-existing differences
between the two groups. The primary concern is unmeasured confounding by
factors such as training workload or pitching biomechanics that may
simultaneously drive velocity increases and affect elbow stress. While
such confounders cannot be fully ruled out, our matching design controls
for the mechanical and workload covariates most plausibly associated with
both velocity changes and injury risk.

\paragraph{Timepoint agnosticism.} Matching across calendar time requires that, for pitcher-starts with the same covariates, the distribution of the potential time to outcome under control does not depend on calendar time:
for all $r, r'$ and for all $t \le t_{\max}$,
\[
  P\big(T_i(0) > t \mid X_i = x, r_i = r\big)
  = P\big(T_i(0) > t \mid X_i = x, r_i = r'\big).
\]
We state this condition on the full survival function rather than on mean survival time, because the SPCE contrasts survival probabilities and equal means do not imply equal survival curves.

This assumption could be violated by long-term trends in pitcher workload management, training practices, or medical care that affect injury risk independently of the matched covariates. We partially address this concern by matching on calendar year and appearance number within the year, and by enforcing exact matching on an indicator for the 2020 pandemic-shortened season.

Because only certain covariates are matched exactly, we additionally rely on potential survival under control varying smoothly enough in the remaining covariates that within-caliper discrepancies induce negligible bias.

\paragraph{Overlap.} Every treated pitcher-start has a positive probability of being assigned to the control condition. Formally, for all $x$ in the support of the covariate distribution among treated pitcher-starts,
\[
  P(Z_i = 1 \mid X_i = x) < 1.
\]
In practice, overlap is enforced through the matching procedure: treated units for which no eligible control exists within the specified covariate calipers are excluded from the analysis, which is why the estimand is defined over the retained treated pitcher-starts $\mathcal{T}_m$ (Section~5.2).

\paragraph{Independent censoring.} We assume that censoring is independent of the potential survival times, conditional on treatment status and the matched covariates:
$$
C_i \perp T_i(z) \mid Z_i, X_i
$$
where $C_i$ denotes the censoring time for unit $i$. This assumption requires that the reasons a pitcher is censored---retirement or end of follow-up on October 1, 2024---are unrelated to their underlying elbow injury risk after conditioning on the matched covariates. 

\paragraph{Stable unit treatment value assumption (SUTVA).} SUTVA assumes that (i) there is no interference between units, i.e., a pitcher's injury outcome is unaffected by the velocity trajectories of other pitchers, and (ii) the treatment 
is well-defined, meaning there is a single version of the velocity increase. The no-interference assumption is plausible given that a pitcher's elbow injury outcome is determined by his own biomechanical load and is not meaningfully affected by the velocity trajectories of other pitchers. To strengthen the single-version assumption, we restrict treatment to sustained four-seam fastball velocity increases of at least $1$ mph, excluding changepoints for other pitch types and smaller velocity fluctuations.

\paragraph{Outcome-independent detection.} Because changepoints are
detected using a pitcher's full velocity series, detected treatment
status $\hat{Z}_i$ depends on pitches thrown after the index date. We
assume that, conditional on the matching covariates and true treatment
status, detected treatment status is independent of the potential
outcomes:
\[
  \hat{Z}_i \perp \big(T_i(0), T_i(1)\big) \mid X_i, Z_i^*.
\]
This assumption plays a role similar to covariate L-exogeneity in \citet{glazer2023robust}, which requires that future covariates used in
matching do not encode information about the outcome; here, the future
velocity data used to define treatment must not encode information about
injury. It requires that injuries occurring after the index date do not
affect whether a true velocity increase is detected. Under this
assumption, errors in changepoint detection (e.g., missed increases due
to limited power or false detections) are unrelated to injury risk and
would bias our estimates toward the null. We discuss ways this assumption
could be violated in Section~\ref{sec:discuss}.

\paragraph{Correct index date specification.} We assume that the changepoint identified by the detection algorithm corresponds to the true onset of the sustained velocity increase, and that the matched game date accurately reflects the analogous reference point for control pitchers. In practice, the detected changepoint may not precisely coincide with the true onset of the velocity shift (see Appendix~B for localization error simulations), and changepoint detection is restricted to regular season starts, meaning pitchers whose velocity increase began during the postseason would not have a changepoint detected until the following season. Both sources of error would tend to bias our estimates toward the null; we discuss this point further in Section~\ref{sec:discuss}.

\section{Results}
The changepoint detection algorithm was run on any pitcher who had at least 80 four-seam fastballs ($N = 623$) and at least one season pitching as a starter (which we define as an average of at least 75 pitches/game for that season). 
We detected 363 changepoints across 252 pitchers.
The initial changepoints of these 252 pitchers composed our candidate treatment data. We then filtered out all starts (for both treated pitchers and candidate control starts) where the pitcher's average number of pitches thrown across their three previous starts was less than 50. This step filtered out starts where the pitcher was likely not currently pitching as a starter. We also filtered out start dates in 2017, as we would not have complete covariate information for those starts. 
These filtering steps left us with 133 candidate treated starts and 14,663 candidate control starts.

\label{sec:results}
\subsection{Covariate balance}

We matched treated to control starts using GroupMatch with instance replacement, applying covariate calipers to ensure that all treated pitcher-starts included in the matched set had at least one comparable control pitcher-start that it could be matched to. This procedure resulted in 53 matched treated starts, paired with 151 control starts. The rest of the candidate treated starts (80) had no control within the caliper on all covariates and were dropped rather than matched to a poor-fitting control. 

The match achieves good balance on the standardized mean difference (defined as treated minus control) and variance ratio between treated units and matched controls \citep{stuart2008best, stuart2010matching}. Balance is excellent across all pitch mechanics covariates. Age exhibits the most imbalance: the standardized mean difference of $-0.311$ exceeds the $\pm 0.25$ threshold, though the variance ratio remains close to 1. 
In a sensitivity analysis with $\delta = 0.5$ (Appendix~C), age is well balanced (standardized mean difference $-0.118$), and the treatment effect estimates lead to the same conclusions.
Covariate balance is summarized in Table~\ref{tab:balance}.

\begin{table}[!ht]
\centering
\caption{Covariate balance after matching}
\label{tab:balance}
\begin{tabular}{lccc}
\toprule
Covariate & Type & Std.\ Mean Diff. & Variance Ratio \\
\midrule
FF velocity (3-start) & Continuous & $-0.030$ & 1.015 \\
Average FF velocity, last 365 days & Continuous & 0.031 & 1.002 \\
Fastball spin rate (3-start) & Continuous & 0.018 & 0.946 \\
Slider spin rate (3-start) & Continuous & $-0.086$ & 0.942 \\
Curveball spin rate (3-start) & Continuous & $-0.071$ & 0.935 \\
FF vertical break (3-start) & Continuous & $-0.082$ & 1.311 \\
Total pitches thrown (3-start) & Continuous & 0.027 & 1.074 \\
\% fastballs thrown (3-start) & Continuous & 0.161 & 1.038 \\
\% sliders thrown (3-start) & Continuous & 0.013 & 1.139 \\
\% curveballs thrown (3-start) & Continuous & $-0.065$ & 1.215 \\
Total pitches, last 365 days & Continuous & $-0.079$ & 0.980 \\
UCL surgery, last 3 yrs & Binary & $-0.019$ & --- \\
Prior UCL surgery & Binary & $0.000^{\dagger}$ & --- \\
Arm/elbow IL stint last season & Binary & $0.000^{\dagger}$ & --- \\
Year is 2020 & Binary & $0.000^{\dagger}$ & --- \\
Age & Continuous & $-0.311$ & 0.974 \\
Game year & Continuous & $-0.090$ & 0.837 \\
Appearance number (in season) & Continuous & $-0.008$ & 1.067 \\
\bottomrule
\end{tabular}
\begin{tablenotes}
\small
\item \textit{Note:} Standardized mean differences (treated minus control) within $\pm 0.25$ and variance ratios within $[0.5, 2]$ are considered balanced \citep{stuart2008best, stuart2010matching}. $^{\dagger}$Exact matched, so treated and control groups are balanced on this covariate by construction.
\end{tablenotes}
\end{table}

\subsection{Treatment effect estimation}

We estimate the treatment effect of a sustained velocity increase, as in Equation~\ref{eq:spce}, on both the UCL surgery and throwing arm IL placement outcomes. We report the treatment effect estimates with 90\% confidence intervals computed via block bootstrap, as well as the underlying survival functions, as in Equation~\ref{eq:km}.

\begin{figure}[!ht]
    \centering
    \includegraphics[width=0.8\linewidth]{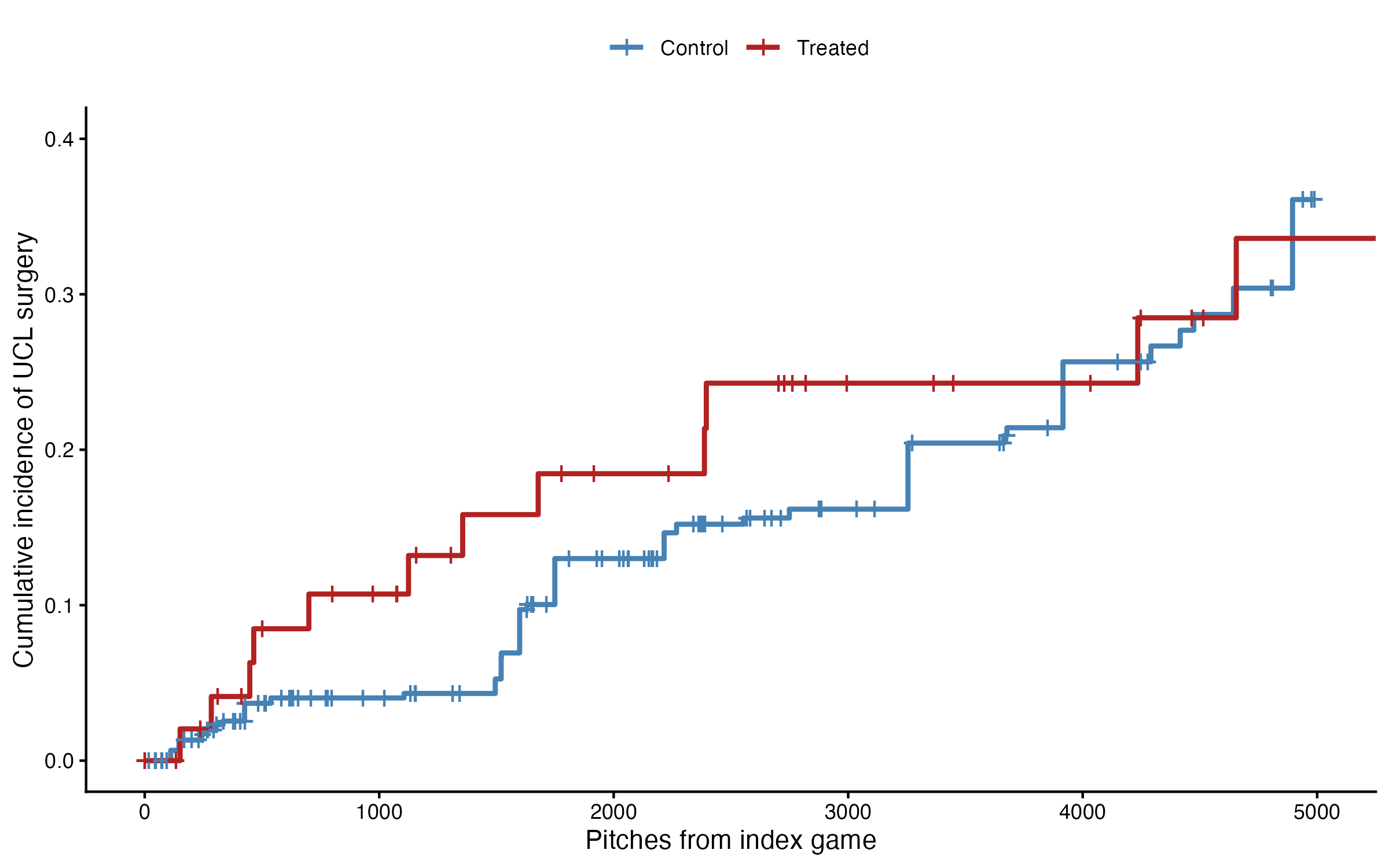}
    \caption{Kaplan-Meier cumulative incidence curves for time to UCL surgery among treated pitchers (those with a sustained fastball velocity increase; red) and their matched controls (blue).}
    \label{fig:km_ucl}
\end{figure}

\begin{figure}[!ht]
    \centering
    \includegraphics[width=0.8\linewidth]{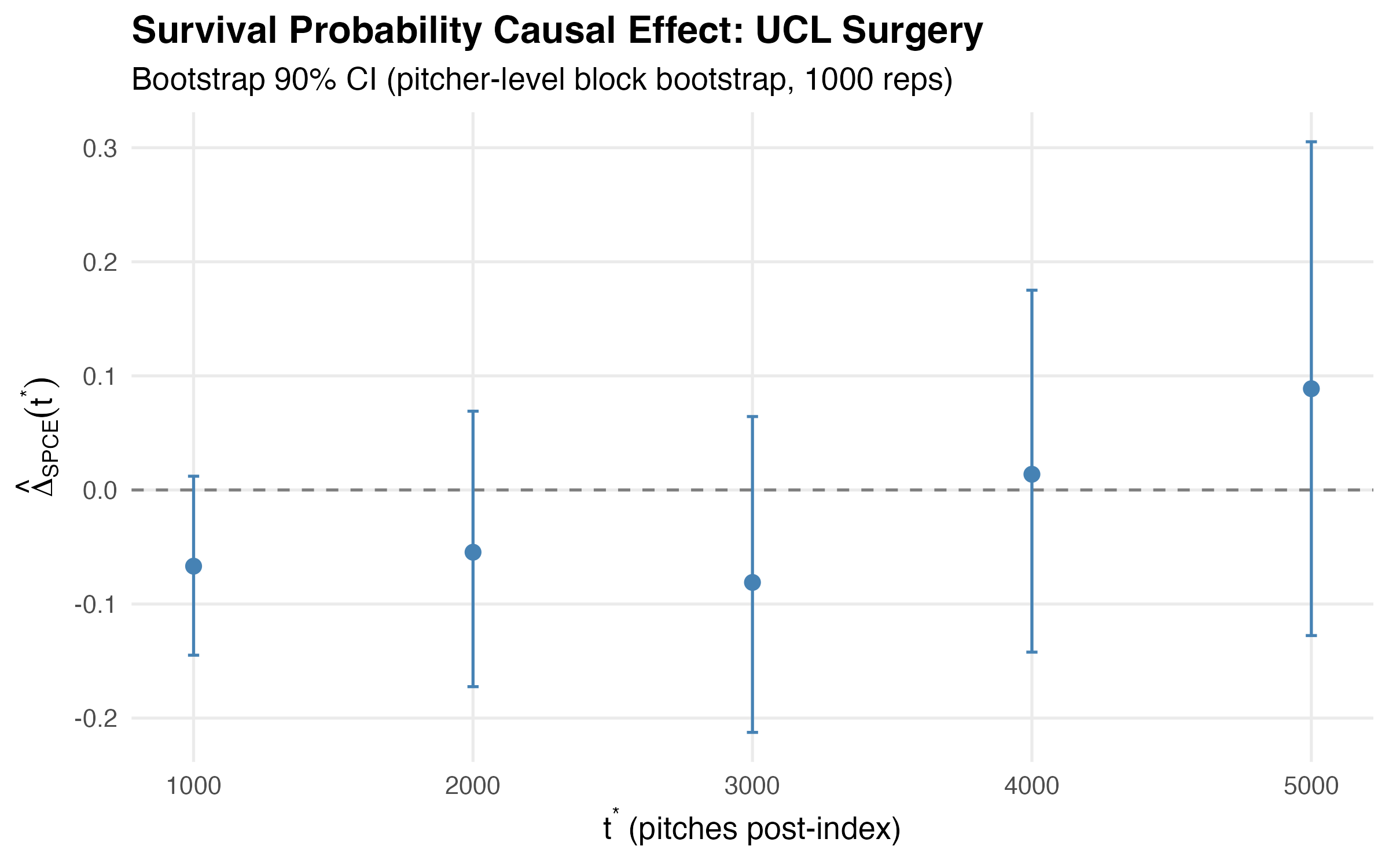}
    \caption{Estimated survival probability causal effect (SPCE) on UCL surgery outcome for $t^* \in \{1000, 2000, 3000, 4000, 5000\}$, with 90\% confidence intervals.}
    \label{fig:spce_ucl}
\end{figure}

\paragraph{UCL surgery outcome.} We find no evidence of an effect of a sustained fastball velocity increase on UCL surgery rate. Figure~\ref{fig:km_ucl} plots the cumulative incidence curves for treated and matched control pitchers. While cumulative incidence is initially elevated for treated pitchers (through 3000 pitches), the curves are nearly identical at later timepoints. The SPCE estimates are negative through 3000 pitches but not statistically significant, and the confidence intervals are wide. Figure~\ref{fig:spce_ucl} plots the SPCE with 90\% confidence interval for each timepoint $t^* \in \{1000, 2000, 3000, 4000, 5000\}$.

As discussed in Section~\ref{sec:discuss}, this null result should be interpreted cautiously given the limited sample size and follow-up available; if an effect exists, it may only emerge over longer horizons than those observable in our data.

\begin{figure}
    \centering
    \includegraphics[width=0.8\linewidth]{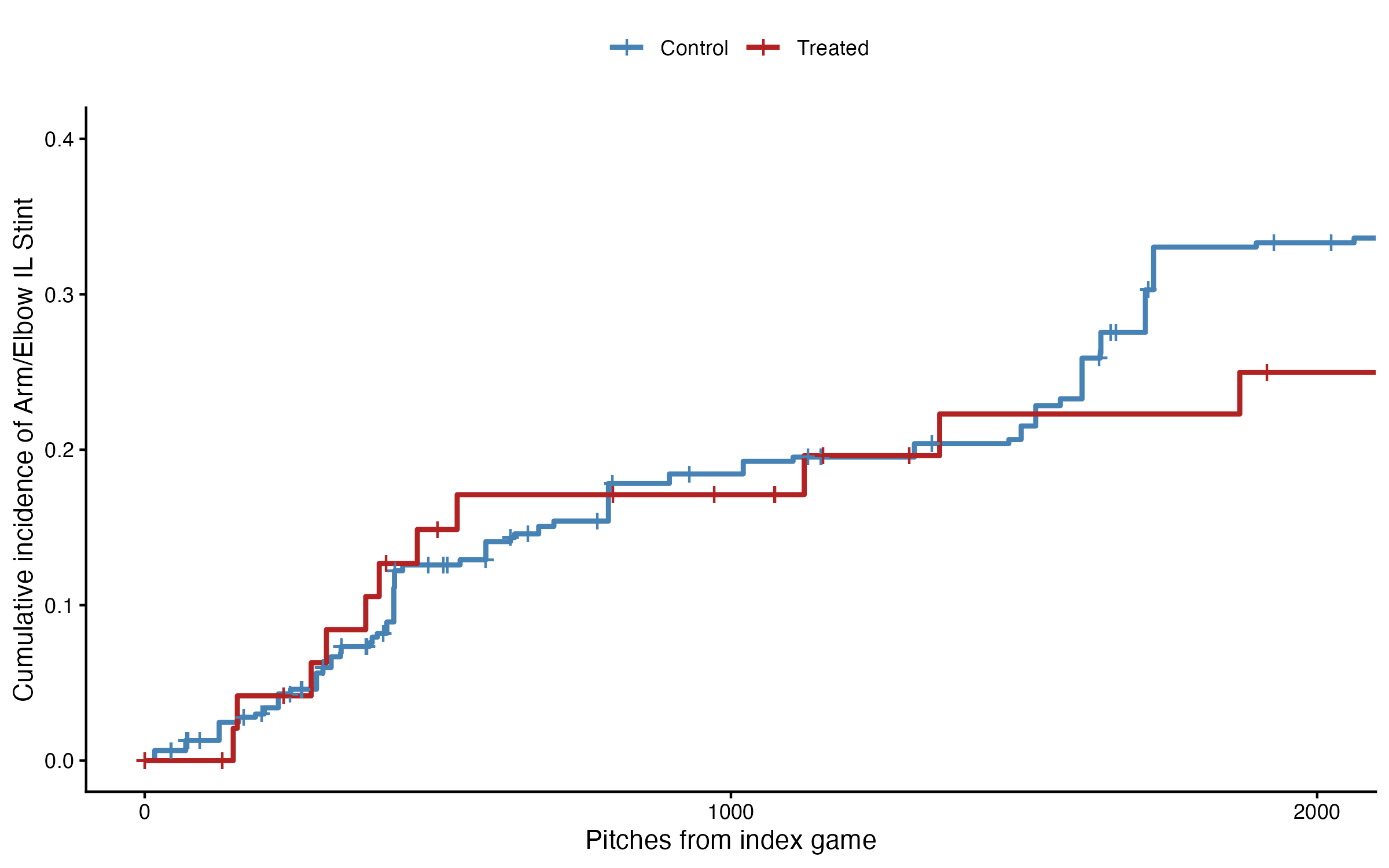}
    \caption{Kaplan-Meier cumulative incidence curves for time to throwing arm IL placement among treated pitchers (those with a sustained fastball velocity increase; red) and their matched controls (blue).}
    \label{fig:km_il}
\end{figure}

\begin{figure}
    \centering
    \includegraphics[width=0.8\linewidth]{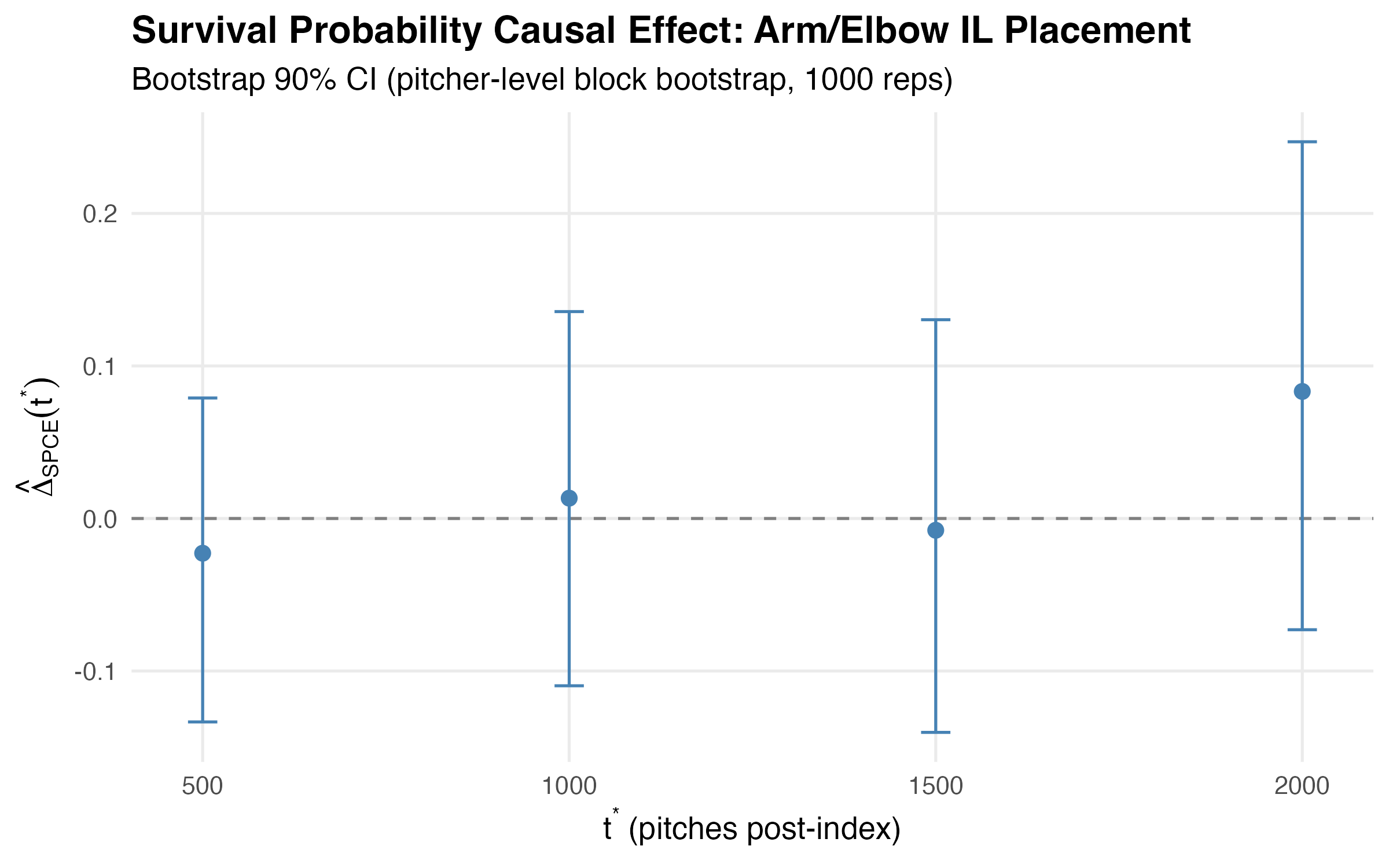}
    \caption{Estimated survival probability causal effect (SPCE) on throwing arm IL placement outcome for $t^* \in \{500, 1000, 1500, 2000\}$, with 90\% confidence intervals.}
    \label{fig:spce_il}
\end{figure}

\paragraph{Throwing Arm IL placement outcome.} We find no evidence of an effect of a sustained fastball velocity increase on throwing arm IL placement. Figure~\ref{fig:km_il} plots the cumulative incidence curves for treated and matched control pitchers, and Figure~\ref{fig:spce_il} plots the estimated SPCE with 90\% confidence intervals. The survival curves are nearly identical and the SPCE is small at every timepoint with confidence intervals containing zero.

\section{Discussion}
\label{sec:discuss}

This paper develops a causal framework for evaluating the effect of a sustained fastball velocity increase on subsequent elbow injury risk in MLB pitchers. To our knowledge, this is the first study to apply formal causal inference methods to estimate the effect of a velocity changepoint on UCL injury risk, as opposed to comparing pitchers who throw at different velocity levels. The prior literature on velocity and elbow injury has largely relied on case-control designs that compare pitch characteristics, including fastball velocity, between pitchers who underwent UCL surgery and those who did not \citep{prodromo_pitch_2016, keller2016major, chalmers_fastball_2016, whiteside_predictors_2016, defroda_risk_2016, portney2019influence, cohen2022using, mastroianni_advanced_2025}. Our analysis asks a fundamentally different question: does a within-pitcher increase in velocity causally elevate subsequent injury risk? 
If velocity increases have little causal effect, the association observed in prior work could reflect selection bias (pitchers who throw harder may differ systematically from those who throw softer in ways that independently affect injury risk) rather than a direct biomechanical effect of velocity itself. As an illustrative example, consider Gerrit Cole; Cole's detected velocity increase in 2018 preceded his UCL surgery by seven years, illustrating that velocity increases do not necessarily result in near-term injury.

We find no statistically significant evidence of an effect on UCL surgery rate nor throwing arm IL placement rate among pitchers who experienced a sustained velocity increase. However, we caution against strong conclusions given the substantial data limitations described below.

Our study is likely underpowered to detect the effect sizes suggested by our point estimates. Low power in this setting is difficult to remedy: the pool of pitchers with a detected velocity changepoint is inherently constrained by the size of the MLB pitcher population, the relatively low base rate of UCL surgery, and the span of Statcast data available, which extends back only to 2017. As more seasons of data accumulate, the same framework applied to a longer observation window will allow for greater power to detect delayed effects that may require several seasons to manifest. Our null UCL surgery result should therefore be interpreted not as evidence of no effect, but as evidence that any effect is not large enough or immediate enough to detect given the data currently available.

Our workload covariates were constructed using MLB pitch data only, meaning that the total pitch count over the last 365 days will undercount true workload for pitchers recently called up from the minor leagues. While this limits our ability to fully characterize workload history for such pitchers, it does mean that our matching procedure effectively compares pitchers on the basis of their Major League workload specifically. We additionally exclude pitchers for whom no eligible caliper match exists on this covariate, which in practice removes recently called-up pitchers without comparable controls. This exclusion is arguably a feature of the design: velocity increases in recently called-up pitchers may partly reflect natural strength development rather than a meaningful departure from an established trajectory, and retaining such cases without suitable comparators could introduce bias.

Some pitchers in our sample transition between starting and relief roles during the follow-up period. Our primary analysis does not censor at the first transition to a relief role, as doing so would substantially reduce our already limited sample size; pitchers who make a small number of relief appearances before returning to a starting role, such as Nick Pivetta, would be unnecessarily censored. Measuring follow-up in pitches thrown rather than calendar time partially mitigates this concern, as pitchers who transition to relief roles accumulate pitches more slowly and therefore contribute less follow-up to the analysis naturally. We acknowledge that censoring at role transition represents a natural alternative that we leave for future work.

While detected changepoint locations are treated as the exact date of entry into treatment, the estimated locations are subject to two sources of error. First, the detected changepoint start may not precisely coincide with the true onset of the velocity shift, introducing some uncertainty in the index date. 
In simulations with a single known changepoint, the detection procedure locates the changepoint to within a few pitches among detected series, which is small relative to the length of a start (see Appendix~B).
Second, changepoint detection is restricted to regular season starts; pitchers whose velocity increase truly began during the postseason would not have a changepoint detected until the following season. In both cases, the index date may be assigned later than the true treatment onset, meaning that the pre-treatment covariate window used for matching may already reflect some post-treatment pitching. This covariate contamination would tend to make treated and control pitchers appear more similar than they truly are at the moment of treatment, biasing our estimates toward the null. Our causal estimates should therefore be interpreted as conservative.

Another potential limitation is that treatment and control status are
defined using post-index velocity data, so injuries after the index date
may affect classification (see Figure~\ref{fig:dag}). An injury shortly after a true changepoint could truncate the series before the increase is confirmed, though we expect this to affect few pitchers, if any, since confirmation requires only a short post-changepoint window (see Appendix~B). Separately, because control pitchers cannot experience a velocity increase at any point in their career, eventual treatment status may itself depend on injury: injuries can shorten careers, leaving fewer opportunities for an increase, or be followed by post-recovery velocity gains. This concern is not specific to our setting. The corresponding assumption, that eventual treatment status is unrelated to potential outcomes given covariates, is standard in rolling enrollment designs with never-treated controls \citep{pimentel2020optimal, glazer2023robust}. The negative control analysis (Appendix D) shows no consistent difference in general injury risk, though with limited power.
Future work could avoid these issues by defining control status using
only information available at the index date, for example, by allowing a pitcher's starts to serve as controls until his first detected changepoint, or by using online changepoint detection, which classifies each start using only prior pitches. These approaches involve tradeoffs, as online detection identifies increases later and may have less power to detect them, and censoring controls at a later changepoint would shorten their follow-up.

While our analysis has limitations, it represents a first step toward a general methodology for causal inference when neither treatment status nor treatment onset is directly observed but both must be inferred from a noisy longitudinal process. Our framework combines changepoint detection to define treatment, matching under rolling enrollment to construct comparisons, and a survival estimand with a causal interpretation, and it makes explicit the assumptions this setting requires. In particular, because the treated and control groups are constructed by a detection procedure that may itself be influenced by subsequent outcomes, identification requires assumptions beyond those of conventional rolling enrollment designs. These challenges arise well beyond baseball, in any
setting where treatment onset must be inferred from the data, and developing methods that relax these assumptions is an important direction for future work.

Future work could apply this framework to examine other factors that the literature has previously identified as associated with UCL injuries. For example, particular pitch usage and workload characteristics have also been identified as potentially associated with UCL injuries \citep{mastroianni_advanced_2025, whiteside_predictors_2016}.

\section*{Acknowledgments}

We thank Sam Pimentel for insightful feedback and helpful discussions on the methodology.

\section*{Appendix A: Typical aging patterns in fastball velocity}
\begin{figure}[!ht]
    \centering
    \includegraphics[width=0.8\linewidth]{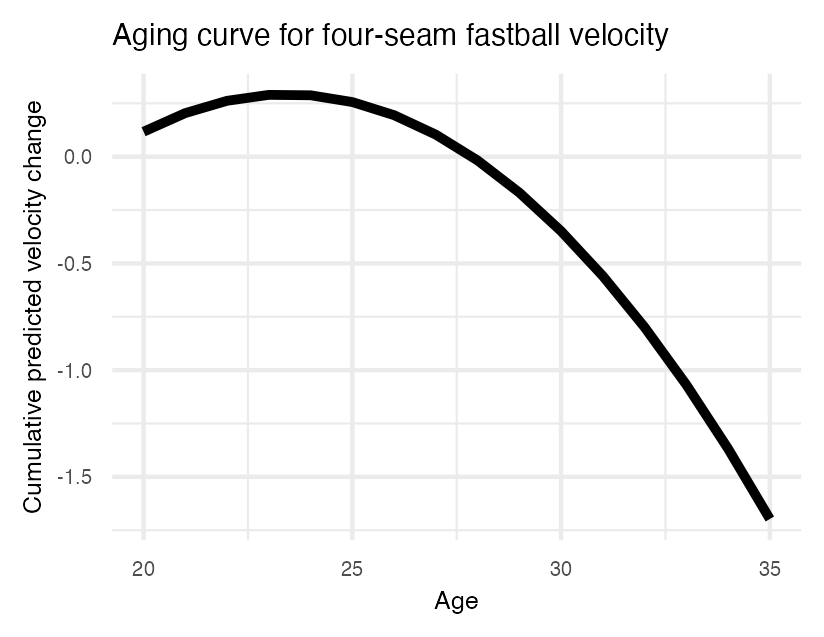}
    \caption{Estimated aging curves for four-seam fastball (FF) velocity. Curves show the expected season-over-season change in velocity (in mph) as a function of pitcher age, estimated via linear regression.}
    \label{fig:velo-ff-age-curve}
\end{figure}

We investigated the typical trajectory of fastball velocity as pitchers age to better understand what constitutes a meaningful increase in fastball velocity. To visualize general aging trends, we compute season-over-season changes in four-seam fastball (FF) velocity and regress these changes on pitcher age using linear regression. The resulting aging curve is shown in Figure~\ref{fig:velo-ff-age-curve}.

FF velocity shows slight improvement (peaking at a cumulative increase of approximately $0.29$ mph) early in a pitcher’s career (ages 20-24), followed by a steady decline beginning in the mid-20s and continuing throughout the remainder of a pitcher’s career. Because these estimates are based on pitchers who remain active from one season to the next, they likely represent an upper bound on the true population-level rate of decline; pitchers who lose velocity more rapidly are less likely to remain in MLB. Actual declines are therefore plausibly even steeper than those observed in Figure~\ref{fig:velo-ff-age-curve}.

Based on these aging curves, an increase in FF velocity, especially larger than 0.5 mph, would represent a departure from a pitcher’s expected trajectory.
This motivates our use of changepoint detection to identify sustained, statistically significant velocity increases, which we then treat as the ``treatment'' in our causal analysis of elbow injury risk.

\section*{Appendix B: Changepoint Localization Simulation}
To examine how precisely the changepoint detection procedure locates a change, we simulate velocity series with a single known change and apply the same procedure used in the main analysis.

\paragraph{Design.} We simulate velocity series of length $n \in \{500, 1000, 2000\}$ pitches, with the changepoint at the midpoint $\tau = n/2$. Before the changepoint, pitch velocities are drawn from $N(93, 1)$; after it, from $N(93 + \Delta, 1)$, where $\Delta$ is the true jump size. All pitches are independent. For each of 1000 replications, the true jump $\Delta$ is drawn from Uniform$(1.1, 2)$ mph, so every true jump exceeds the minimum detectable jump $\delta = 1$ mph. We apply binary segmentation with split-sample inference ($\alpha = 0.05$, minimum segment length 80 pitches). When more than one changepoint is returned, we record the one closest to the true changepoint.

\paragraph{Results.} Table~\ref{tab:cp-loc} summarizes detection and localization. Detection probability decreases as the series shortens, from 96.8\% with 1000 pitches on each side of the changepoint to 83.1\% with 250. Among detected series, localization error is small and similar across lengths: the mean absolute error is between 2.6 and 2.8 pitches, and the detected changepoint tends to fall slightly before the true one (mean signed error between $-0.8$ and $-1.1$ pitches). A typical pitcher-start contains about 30 fastballs on average, so errors of this size will usually place the index date in the correct start or an adjacent one.

\begin{table}[ht]
\centering
\caption{Changepoint detection and localization by series length. True jump $\Delta \sim$ Uniform$(1.1, 2)$ mph, $\delta = 1$ mph, 1000 replications per row. Errors are among detected series; negative values indicate the detected changepoint precedes the true one.}
\label{tab:cp-loc}
\begin{tabular}{rrrr}
\hline
Pitches per side & Detection rate & Mean abs. error & Mean signed error \\
\hline
1000 & 0.968 & 2.71 & $-0.82$ \\
500  & 0.916 & 2.80 & $-0.90$ \\
250  & 0.831 & 2.56 & $-1.06$ \\
\hline
\end{tabular}
\end{table}

\section*{Appendix C: Sensitivity Analysis}

We consider the treatment effect for different values of the minimum detectable jump size $\delta$. The main analysis uses $\delta = 1$ mph. Here we repeat the full pipeline (changepoint detection, matching, and SPCE estimation) with $\delta = 0.5$ mph, which Appendix~A identifies as the smallest increase that departs from a pitcher's expected aging trajectory. All other design choices, including covariates, calipers, exact-match variables, the variable matching ratio ($k_{\max} = 10$), and the block bootstrap, are unchanged.

\paragraph{Covariate balance.} Table~\ref{tab:balance-delta05} summarizes balance after matching. Seventeen of the eighteen covariates are within the $\pm 0.25$ threshold for the standardized mean difference. The exception is FF vertical break ($0.271$), and all variance ratios are within $[0.5, 2]$. Age, which exceeded the threshold in the main analysis, is balanced here ($-0.118$).

\begin{table}[ht]
\centering
\caption{Covariate balance after matching ($\delta = 0.5$)}
\begin{tabular}{llrr}
\hline
Covariate & Type & Std. Mean Diff. & Variance Ratio \\
\hline
FF velocity (3-start) & Continuous & $-0.042$ & 1.030 \\
Average FF velocity, last 365 days & Continuous & $-0.037$ & 1.033 \\
Fastball spin rate (3-start) & Continuous & $-0.086$ & 0.929 \\
Slider spin rate (3-start) & Continuous & $-0.150$ & 0.921 \\
Curveball spin rate (3-start) & Continuous & $-0.054$ & 0.958 \\
FF vertical break (3-start) & Continuous & $0.271$ & 1.154 \\
Total pitches thrown (3-start) & Continuous & $0.149$ & 0.935 \\
\% fastballs thrown (3-start) & Continuous & $-0.030$ & 1.009 \\
\% sliders thrown (3-start) & Continuous & $-0.054$ & 1.085 \\
\% curveballs thrown (3-start) & Continuous & $-0.074$ & 1.077 \\
Total pitches, last 365 days & Continuous & $0.032$ & 1.079 \\
UCL surgery, last 3 yrs & Binary & $0.016$ & --- \\
Prior UCL surgery & Binary & $0.000^\dagger$ & --- \\
Arm/elbow IL stint last season & Binary & $0.000^\dagger$ & --- \\
Year is 2020 & Binary & $0.000^\dagger$ & --- \\
Age & Continuous & $-0.118$ & 1.028 \\
Game year & Continuous & $-0.073$ & 0.921 \\
Appearance number (in season) & Continuous & $0.008$ & 0.935 \\
\hline
\end{tabular}
\\[2pt]
\footnotesize Note: Standardized mean differences (treated minus control) within $\pm 0.25$ and variance ratios within $[0.5, 2]$ are considered balanced \citep{stuart2008best, stuart2010matching}. $^\dagger$Exact matched, so treated and control groups are balanced on this covariate by construction.
\label{tab:balance-delta05}
\end{table}

\begin{figure}[ht]
\centering
\includegraphics[width=0.8\textwidth]{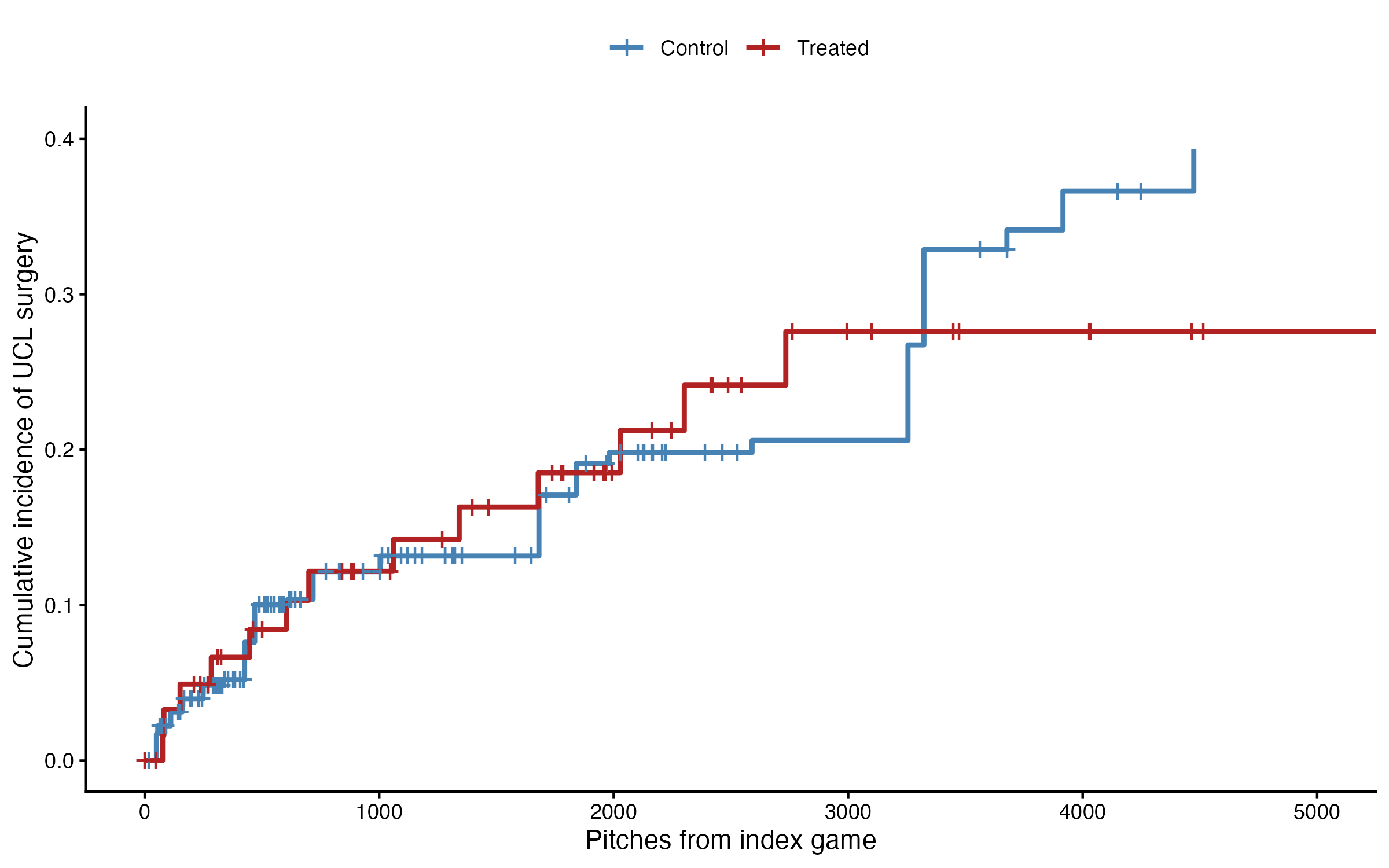}
\caption{Kaplan-Meier cumulative incidence curves for time to UCL surgery among treated pitchers
(red) and matched controls (blue), $\delta = 0.5$.}
\label{fig:km-ucl-delta05}
\end{figure}

\begin{figure}[ht]
\centering
\includegraphics[width=0.8\textwidth]{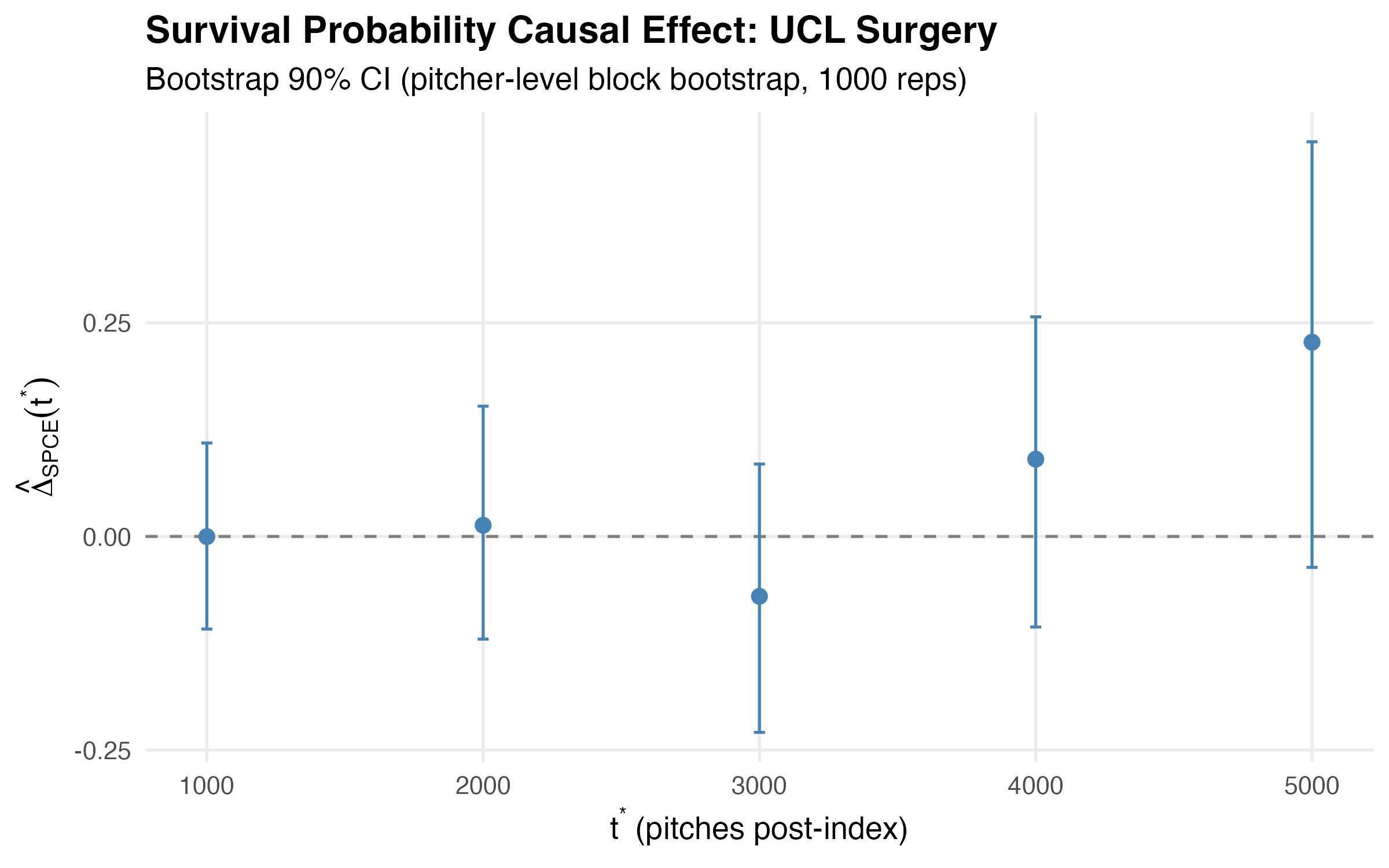}
\caption{Estimated SPCE on UCL surgery for
$t^* \in \{1000, 2000, 3000, 4000, 5000\}$, with 90\% confidence intervals,
$\delta = 0.5$.}
\label{fig:spce-ucl-delta05}
\end{figure}

\paragraph{UCL surgery.} Figure~\ref{fig:km-ucl-delta05} shows the Kaplan-Meier curves and Figure~\ref{fig:spce-ucl-delta05} the estimated SPCE with 90\% confidence intervals. As with $\delta = 1$, we do not find evidence of an effect on UCL surgery: all 90\% intervals contain zero, and they remain wide.

\begin{figure}[ht]
\centering
\includegraphics[width=0.8\textwidth]{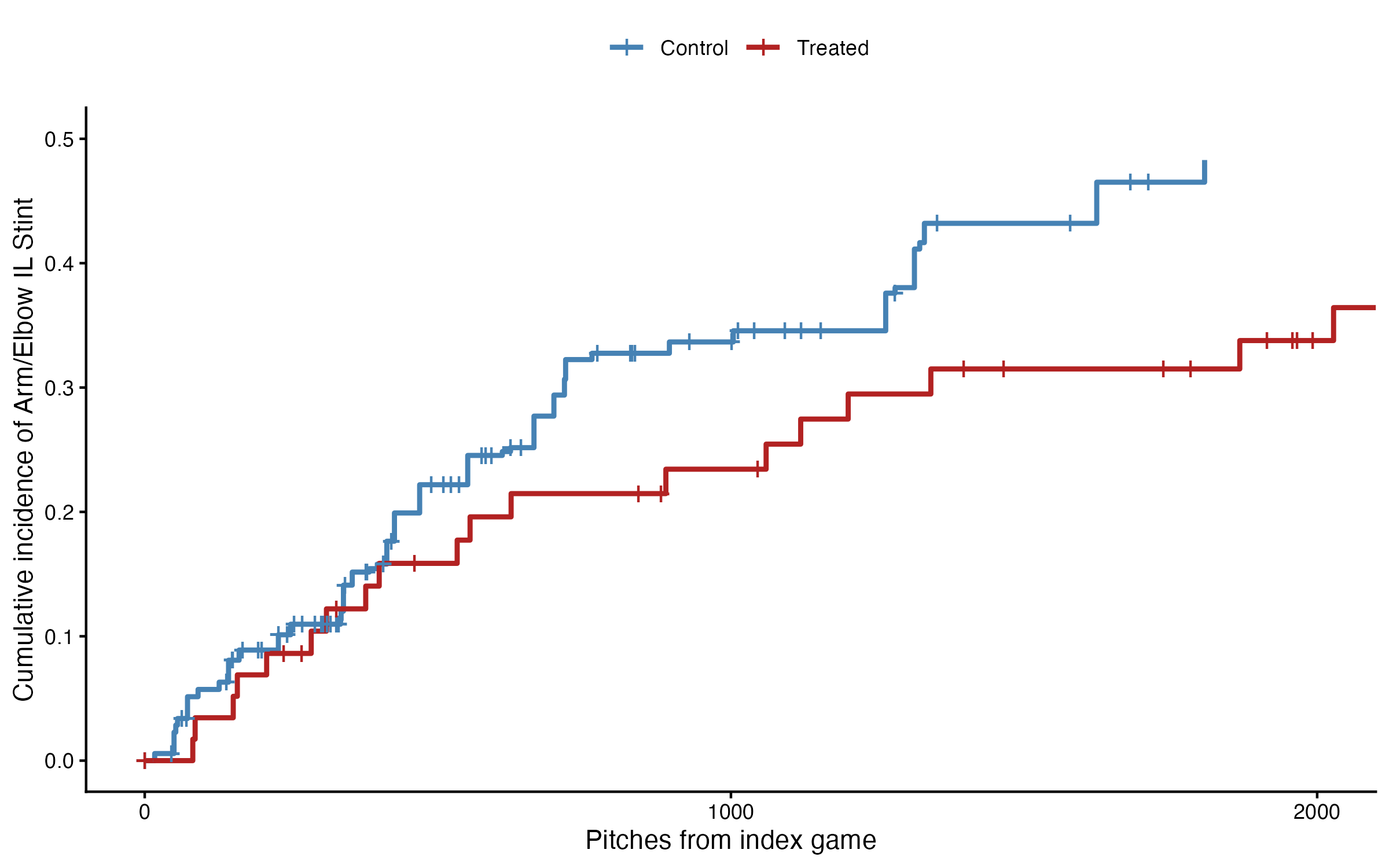}
\caption{Kaplan-Meier cumulative incidence curves for time to throwing arm IL placement among treated pitchers (red) and matched controls (blue), $\delta = 0.5$.}
\label{fig:km-il-delta05}
\end{figure}

\begin{figure}[ht]
\centering
\includegraphics[width=0.8\textwidth]{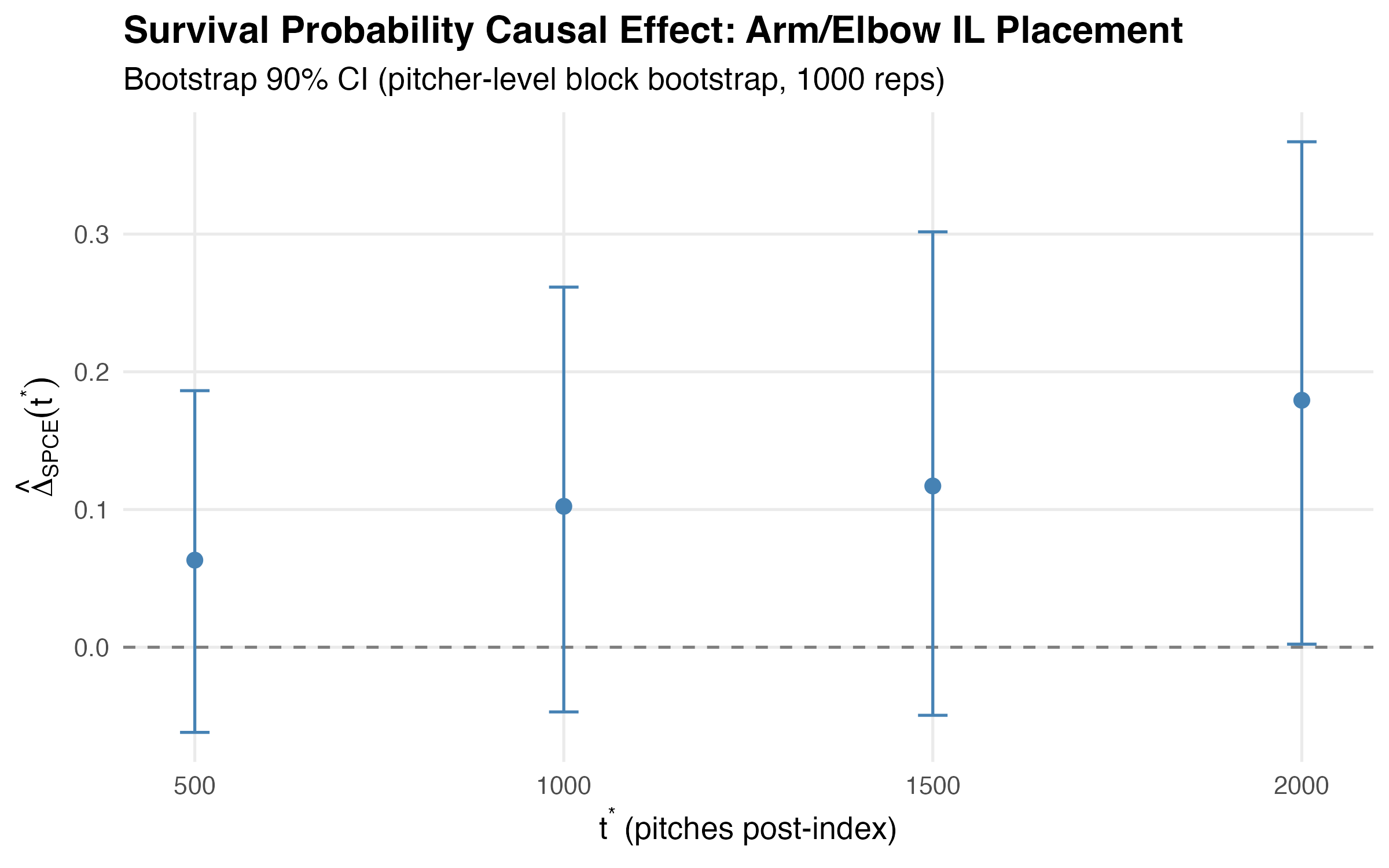}
\caption{Estimated SPCE on throwing arm IL placement for
$t^* \in \{500, 1000, 1500, 2000\}$, with 90\% confidence intervals,
$\delta = 0.5$.}
\label{fig:spce-il-delta05}
\end{figure}

\paragraph{Throwing arm IL placement.} Figures~\ref{fig:km-il-delta05} and \ref{fig:spce-il-delta05} show the corresponding results for IL placement. We do not find evidence that velocity increases elevate the risk of arm/elbow IL placement.

\section*{Appendix D: Negative Control Outcome Analysis}

Our primary outcomes are time to UCL surgery and time to throwing arm injured-list (IL) placement. A concern in any observational comparison of treated pitchers (those with a detected increase in fastball velocity, defined here by a changepoint of $\delta = 1$ mph) and matched control pitchers is that the groups may differ in general injury risk for reasons not captured by the matching covariates, such as underlying health or team medical practices. These differences could produce spurious effects or mask true ones. To assess this, we repeated the analysis with a negative control outcome: an injury type that shares these general determinants of injury risk but that a change in fastball velocity should not plausibly cause.

The negative control event was the first IL placement for a lower-leg, knee, ankle, or foot injury (IL body-part categories “Lower Leg/Knee” and “Ankle/Foot/Toes”) after the index date. These injuries in pitchers are largely acute or incidental and are not on the throwing-arm kinetic chain. All other elements were identical to the primary analysis: the same matched sample (53 treated pitchers and 151 matched control rows, with control weights of $1/n_c$ within each matched set), index dates, censoring at the last observed game or study end (October 1, 2024), time scale (pitches thrown after the index game), and estimator. We estimated the survival probability causal effect, $\hat{\Delta}_{\text{SPCE}}(t^*) = \hat{S}_1(t^*) - \hat{S}_0(t^*)$, at $t^* \in \{500, 1000, 1500, 2000\}$ pitches, with 90\% percentile confidence intervals from a pitcher-level block bootstrap (1000 replicates).

\begin{figure}
    \centering
    \includegraphics[width=0.8\linewidth]{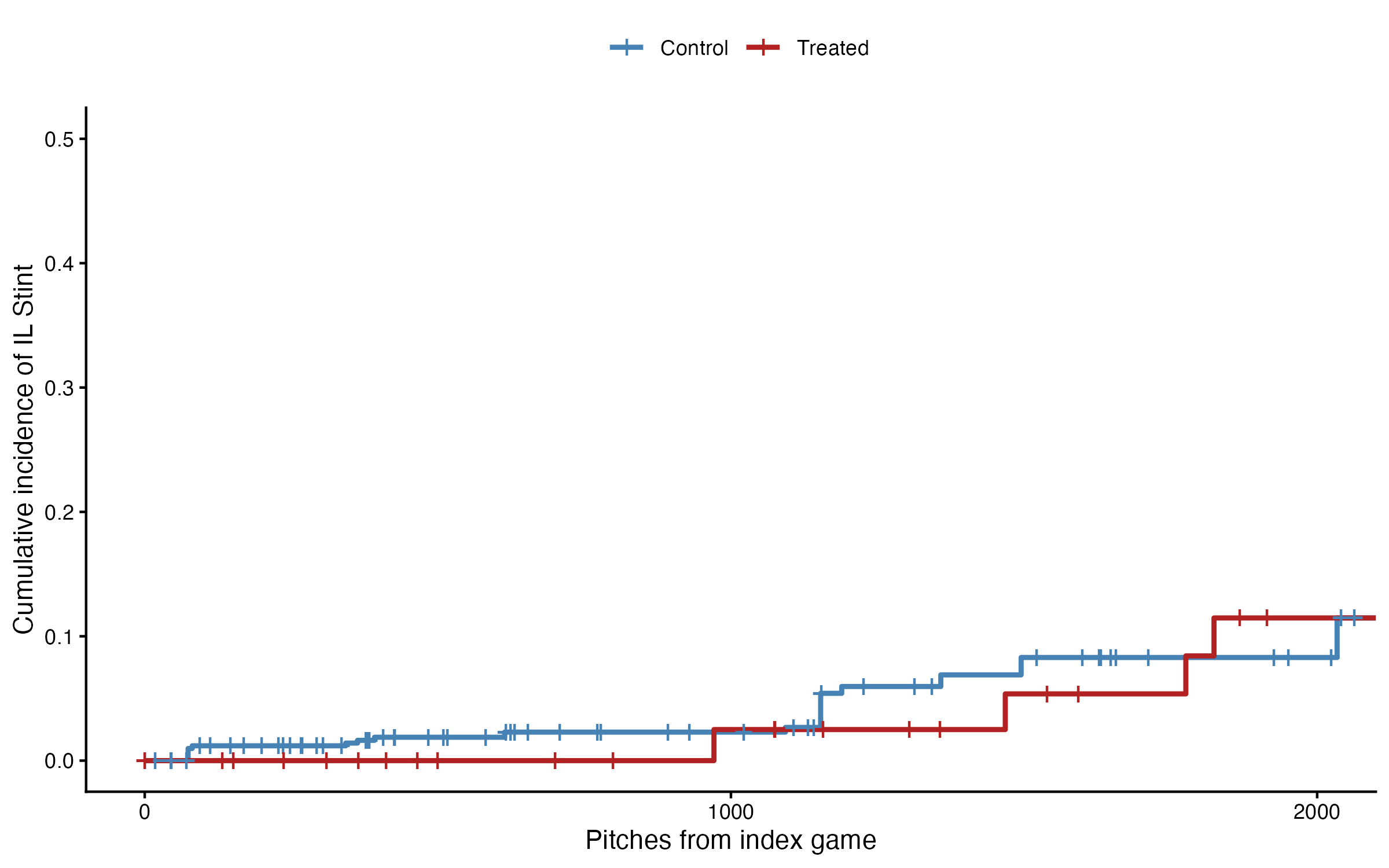}
    \caption{Cumulative incidence of lower-body (knee/ankle) injured-list placement by pitches thrown after the index game, for treated pitchers (red) and matched control pitchers (blue). Control units are weighted by the inverse of the number of controls in their matched set. Tick marks denote censored observations.}
    \label{fig:neg_control_km}
\end{figure}

There were 8 negative control events among treated units and 19 among control rows. Cumulative incidence remained below 0.12 in both arms through 2000 pitches, and follow-up was similar across arms (see Figure~\ref{fig:neg_control_km}). 

\begin{figure}
    \centering
    \includegraphics[width=0.8\linewidth]{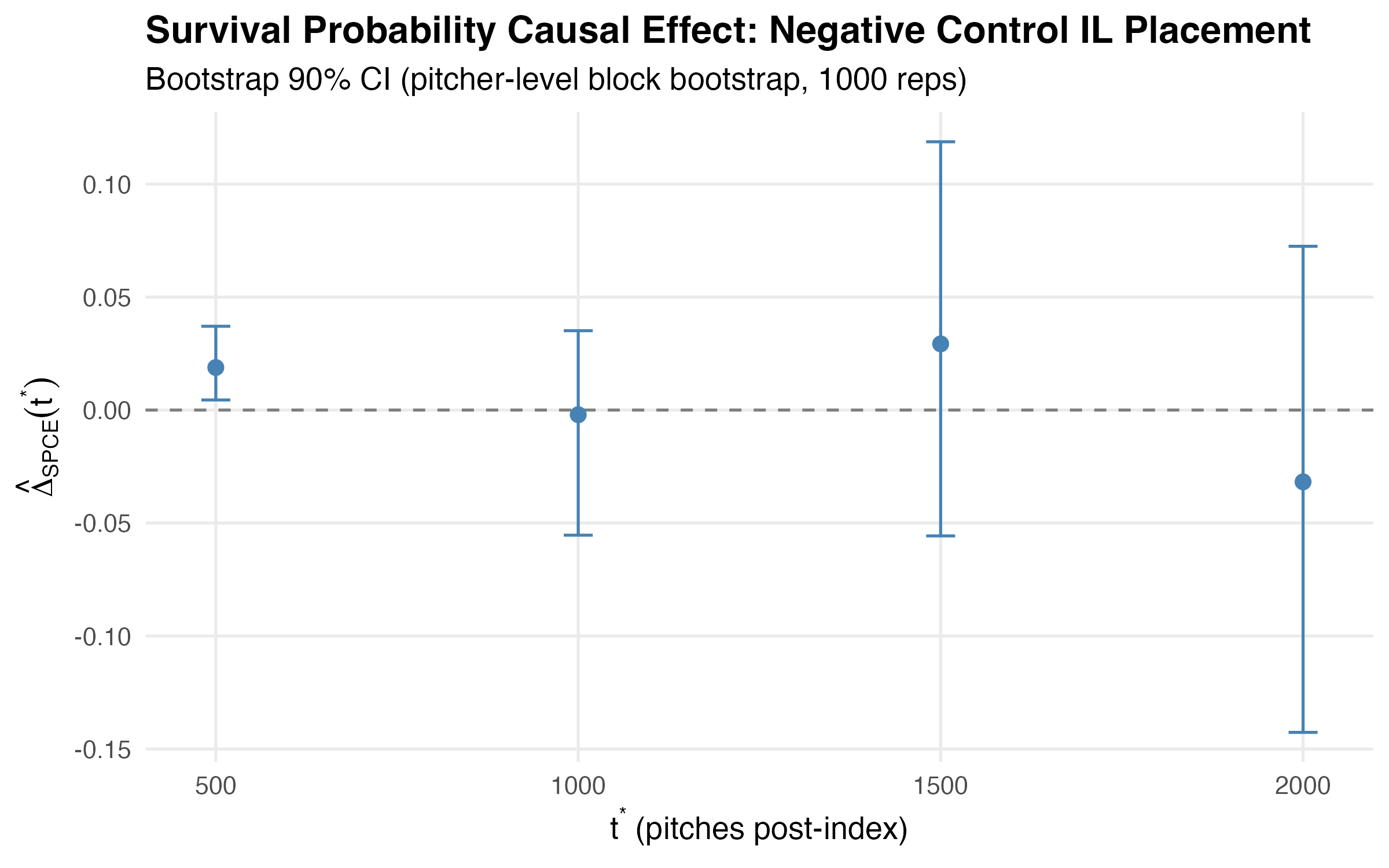}
    \caption{Negative control survival probability causal effect for lower-body IL placement at $t^* \in \{500, 1000, 1500, 2000\}$ pitches after the index game. Points are estimates and bars are 90\% percentile intervals from a pitcher-level block bootstrap (1000 replicates).}
    \label{fig:spce_neg_control}
\end{figure}

Estimated effects were small and inconsistent in direction (see Figure~\ref{fig:spce_neg_control}): $\hat{\Delta}_{\text{SPCE}}$ was approximately 0.02, 0.00, 0.03, and -0.03 at 500, 1000, 1500, and 2000 pitches, respectively. The 90\% intervals covered zero at all time points except 500 pitches. At 500 pitches the interval narrowly excluded zero. No treated unit had a negative control event before about 970 pitches, so the treated survival estimate was 1 in nearly all bootstrap replicates and this interval reflects variability in only the control arm; we do not interpret it as evidence of a difference.

The negative control analysis found no evidence that treated and matched control pitchers differ systematically in general injury risk, which supports the validity of the matched design for the primary outcomes.

\bibliographystyle{agsm}
\bibliography{bib}

\end{document}